\documentclass[journal]{IEEEtran}
\usepackage{amsmath,amsfonts}
\usepackage{algorithmic}
\usepackage{algorithm}
\usepackage{array}
\usepackage[caption=false,font=normalsize,labelfont=sf,textfont=sf]{subfig}
\usepackage{textcomp}
\usepackage{stfloats}
\usepackage{url}
\usepackage{xcolor}
\usepackage{verbatim}
\usepackage{graphicx}
\usepackage{cite}
\usepackage{cuted}
\usepackage{booktabs}
\usepackage{tikz}
\usepackage{orcidlink}
\usetikzlibrary{calc}
\usepackage[normalem]{ulem}
\usetikzlibrary{shapes.geometric, arrows.meta, positioning}

\makeatletter
\newcommand\captionof[1]{\def\@captype{#1}\caption}
\makeatother
\usepackage{enumitem}
\setlist{nosep,leftmargin=*}
\AtBeginDocument{%
  \setlength{\abovedisplayskip}{3pt plus 1pt minus 1pt}%
  \setlength{\belowdisplayskip}{3pt plus 1pt minus 1pt}%
  \setlength{\abovedisplayshortskip}{1pt plus 1pt}%
  \setlength{\belowdisplayshortskip}{2pt plus 1pt minus 1pt}%
}
\newcommand\qt[1]{\textit{``#1''}}

\begin{document}

\bstctlcite{IEEEexample:BSTcontrol}

\title{NLtoInsight: A Multi-Agent Framework for Large Scale Scientific Data Exploration}

\author{Ishrat Jahan Eliza$^{1}$\,\orcidlink{0000-0003-3087-5951},
        Arleth Salinas$^{1}$\,\orcidlink{0000-0003-1804-3511},
        Zhimin Li$^{2}$\,\orcidlink{0000-0003-4324-741X},
        Aashish Panta$^{1}$\,\orcidlink{0009-0001-5843-2098},
        Alper Sahistan$^{1}$\,\orcidlink{0000-0002-3480-7713},
        Amy Gooch$^{3}$\,\orcidlink{0000-0002-1612-6674},
        and Valerio Pascucci$^{1}$\,\orcidlink{0000-0002-8877-2042}\\[2pt]
        {\small $^{1}$Scientific Computing and Imaging Institute, University of Utah, USA\quad
        $^{2}$Oak Ridge National Laboratory, USA\quad $^{3}$ViSOAR LLC, USA}}

\markboth{Preprint --- Submitted to IEEE Transactions on Visualization and Computer Graphics}%
{Eliza \MakeLowercase{\textit{et al.}}: NLtoInsight}

\maketitle

\begin{tikzpicture}[remember picture, overlay]
  \node[anchor=south, yshift=12pt, align=center, font=\footnotesize] at (current page.south) {%
    This work has been submitted to the IEEE TVCG for possible publication.\\
    Copyright may be transferred without notice, after which this version may no longer be accessible.%
  };
\end{tikzpicture}%
\begin{abstract}
Scientists face major visualization challenges with increasingly massive and complex datasets that reach terabytes or petabytes, which demand custom infrastructure, substantial computational power, and deep visualization expertise to transform into meaningful, explorable visualizations.
To address this barrier, we propose a new framework, NLtoInsight, that provides a natural language interface, enabling non-visualization experts to explore complex, large-scale scientific data without writing a single line of code to handle the underlying computational and visualization complexity. 
NLtoInsight is designed as a multi-agent system that combines dataset context with empirical performance to automate insight generation from large-scale dataset exploration in a resource-constrained setting.
We evaluate NLtoInsight on four scientific datasets ranging from gigabytes to petabytes, across 88 natural language queries, with various time budgets, using commodity hardware. Alongside, we conduct user studies with domain scientists and visualization experts.
The results show that NLtoInsight's results are valid for 76.2\% of key insights, compared with 56.4\% for a single-agent ReAct baseline with the same inputs, while making estimated resource-fidelity trade-offs and limitations explicit through an inspectable workflow.

\end{abstract}
\begin{figure*}[!t]
    \centering
    \includegraphics[width=0.99\linewidth]{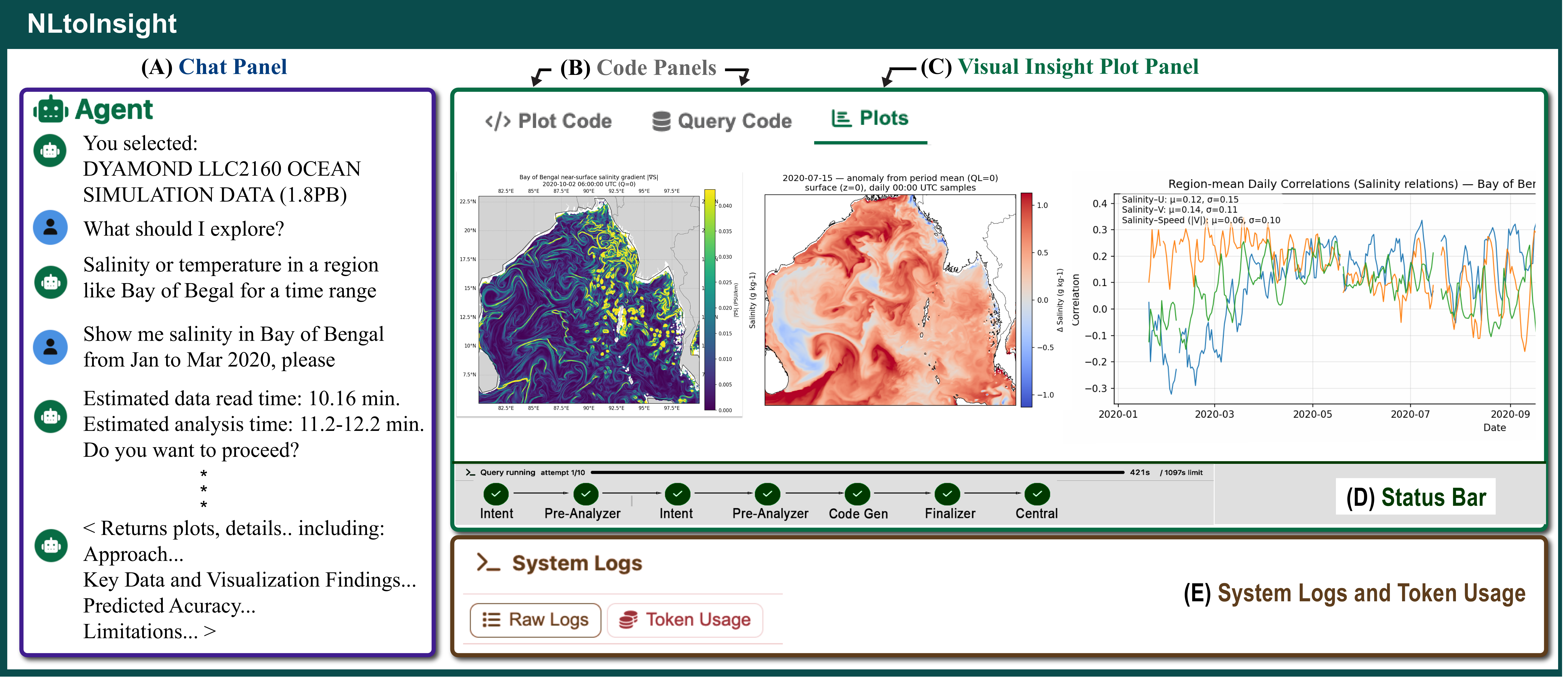}
    \caption{Our NLtoInsight interface for natural language exploration of terascale and petascale datasets. The single-page design seamlessly integrates user-AI via the (A) Chat Panel, programmatic transparency through the (B) LLM-generated Code panels and (E) System Logs, multi-modal outputs in the (C) Visual Insights Panel, and real-time execution tracking via the (D) Status Bar. Unlike existing natural language interfaces that restrict exploration to datasets fitting within an LLM's context window and local disk, or lack awareness of computational costs, our framework uniquely brings LLM reasoning directly to massive data, autonomously negotiating quality-speed trade-offs before committing to expensive rendering pipelines.}
    \vspace{-2mm}
    \label{fig:ui}
\end{figure*}

\section{Introduction}
\IEEEPARstart{L}{arge}-scale scientific datasets contain a tremendous amount of information about real-world phenomena, yet their sheer scale makes it challenging for domain scientists to distill and process it into visualizations that extract insights. Before anything is rendered, an exploration task requires dozens of interdependent decisions: which spatial region to examine, which of thousands of timesteps to sample, which variables to compare, and how to balance resolution, sampling configurations against computation time. This iterative process, where each unsuccessful attempt may require hours of computation to yield uninformative insights, consumes significant time in large-scale data workflows ~\cite{kwan, Bai}. Moreover, computational power is not uniform across scientists, phases, and environments. Scalable data access and resource-aware planning are two fundamental hurdles in large-scale data exploration.

The latest advancements in Multimodal Large Language Models (MLLMs) have shown promise in incorporating natural language into data analysis workflows. Existing natural language interfaces for visualization, however, target small-to-moderate datasets that fit in memory or an LLM's context window ~\cite{matplotagent, narechania2020nl4dv, zhao2024leva, zhao2024lightva}, generate scripts for HPC-native tools such as ParaView~\cite{chatvis, liu2025paraview}, or optimize specific visualization parameters~\cite{ava_liu_2024}. To our knowledge, prior works do not estimate what a request will cost and communicate whether exploration is affordable within a user-specified resource budget. Thus, existing autonomous systems fail to provide users with low-fidelity, affordable insights within explicit accuracy trade-offs.   
These constraints motivate us to design an autonomous system that decides how much data to read to extract insights from large-scale datasets. Our design employs a fundamentally different approach: rather than bringing data to the LLM (impossible at petascale/terascale), we bring LLM reasoning to the data. We present NLtoInsight, a novel multi-agent framework that integrates multiple LLM agents to autonomously understand data scales, multi-resolution representations, estimate execution costs from empirical evidence, negotiate user time budgets, expose resulting trade-offs, and support inspection of the resulting visual and textual insights from large-scale data.  NLtoInsight builds on OpenVisus~\cite{pascucci2012visus, panta2024web} for multiresolution, subset-based access; its focus is the orchestration layer that connects natural-language intent, dataset context, and empirical cost estimates, executable analysis, and vision-guided revision.
The main contributions of this paper are:
\begin{itemize}

\item {\bf Context-Aware Knowledge Bases}, constructed in a
preprocessing stage that analyzes metadata and contextual
information, allow LLM agents to reason about the variables,
units, temporal extent, and resolution levels of terabyte- to
petabyte-scale datasets without loading them.

\item {\bf Resource-Aware Cost Model} leverages the
multiresolution and multivariate structure of massive datasets
to estimate query execution time and data volume. It also communicates the resulting trade-offs between resource
usage and output quality, allowing informed
decisions to be made before execution.

\item {\bf Vision-Guided Evaluation Rubric (VGER)}
is a five-dimensional self-evaluation rubric for LLMs to visually inspect and improve interpretability of generated visual insights. %

\item {\bf Multi-agent Orchestration} operationalizes natural language exploration of large-scale datasets via robustly connecting the above components, and communicates insight in text and visual formats that bridge the data exploration gap.
\end{itemize}

\noindent We evaluate our framework using: 1) a systematic evaluation, 2) a user study in Section~\ref{sec:eval}.

\section{Related Work}
We examine visualization tools and their associated complexities for users. We also discuss the emergence of LLM-based natural language interaction in scientific visualization.
  
\subsection{State-of-the-Art Visualization Tools}
Popular open-source interactive scientific visualization tools, such as ParaView~\cite{squillacote2007paraview} and VisIt~\cite{data2012visit}, built upon the Visualization Toolkit (VTK)~\cite{schroeder2000visualizing}, provide graphical interfaces. However, these systems typically require a visualization expert to define visualization parameters, such as camera position, color maps, transfer functions, and timesteps for time-varying datasets. Other simplifying approaches, such as event graphs~\cite{Yu10}, or AniViz~\cite{akiba2009aniviz} still require users to identify and configure an appropriate template for their data, implicitly demanding familiarity with visualization design. Recent methods such as CoordNet~\cite{han2022coordnet} and SSR-TVD~\cite{han2023ssr} use neural networks to learn a complex representation of volumetric data that improves the rendering algorithm itself and does not facilitate the translation of domain knowledge into the rendering pipeline. Large-scale visualization frameworks, ranging from out-of-core and cloud-streaming systems such as OpenVisus~\cite{pascucci2012visus, panta2024web} to HPC-native distributed rendering approaches~\cite{Sarton2023SotaLargeVolVis, Sahistan2024VisNonTrivialPart, Zellmann2022Islands} have established powerful low-level capabilities for visualizing massive scientific datasets.
However, they fall short of delivering an intuitive, on-demand exploration experience and place the cognitive burden squarely on the user.

The user must decide \textit{which} variables to visualize within multi-channel data, \textit{when} to sample from thousands of time steps, \textit{where} to focus spatially, and \textit{how} to trade off data reduction against computational cost~\cite{7498287}. NLtoInsight addresses these decisions by autonomously reasoning about visualization based on natural-language intent, transparently estimating execution costs, and negotiating trade-offs with users, allowing scientists to focus cognitive effort on scientific interpretation rather than on visualization parameter tuning.  
\vspace{-2.7mm}
\subsection{LLM-based Tools for Scientific Data Visualization}
Natural language has emerged as an interaction modality for visualization systems, lowering barriers for non-expert users by enabling query-based data exploration with visual outputs~\cite {fu2020quda, 10026499}.
Shen et al.~\cite{9699035} demonstrated that Visualization-oriented Natural Language Interfaces classified existing tools into seven categories based on their stages, including query interpretation, data transformation, and visual encoding. NL4DV~\cite{narechania2020nl4dv} 
demonstrated the feasibility of generating basic charts from text descriptions.

A growing trend in visualization research is the integration of LLMs into the information-visualization design process~\cite{shin2025visualizationary, misvisfix} and the visual-analysis pipeline in various domains~\cite{rashik2025claimate, kim2024phenoflowhumanllmdrivenvisual}. Using LLM-generated feedback, researchers aim to improve visualization design, enhance analytical capabilities~\cite{kim2024phenoflowhumanllmdrivenvisual, ava_liu_2024, Tian_2025}, lower the barrier to using complex visualization systems~\cite{zhao2024leva,zhao2024lightva,gao2024fine,11762272, NL2ani}, and improve the overall user experience. However, existing NL interfaces face scalability constraints: systems for information visualization assume datasets fit within LLM context windows (typically $<$ 100 MB after preprocessing)~\cite{narechania2020nl4dv, 
gao2024fine}, inherently excluding terascale scientific data in which single time steps may exceed 50~GB. In scientific visualization, MLLM agents instead drive the rendering and analysis tools themselves. They tune volume transfer functions and edit scene appearance from language-defined objectives~\cite{ava_liu_2024, ai2025nli4volvis, jeong2024text}, generate and repair ParaView scripts~\cite{chatvis} or operate the application through a tool protocol, as in ParaView-MCP~\cite{liu2025paraview}, and coordinate several agents to explore large scientific simulation data~\cite{10.1145/3731599.3767342}.

None of these systems, however, reason about what a request will cost \textit{before} it runs, so users cannot decide whether an exploration is affordable given their resources. NLtoInsight closes this gap with empirical cost profiles that predict execution time before any data is read (Section~\ref{sec:paa}) and a negotiation that selects a reduction strategy within the user's time budget, stating the trade-offs of the choice.

\begin{figure*}[!t]
         \centering \includegraphics[width=1\textwidth]{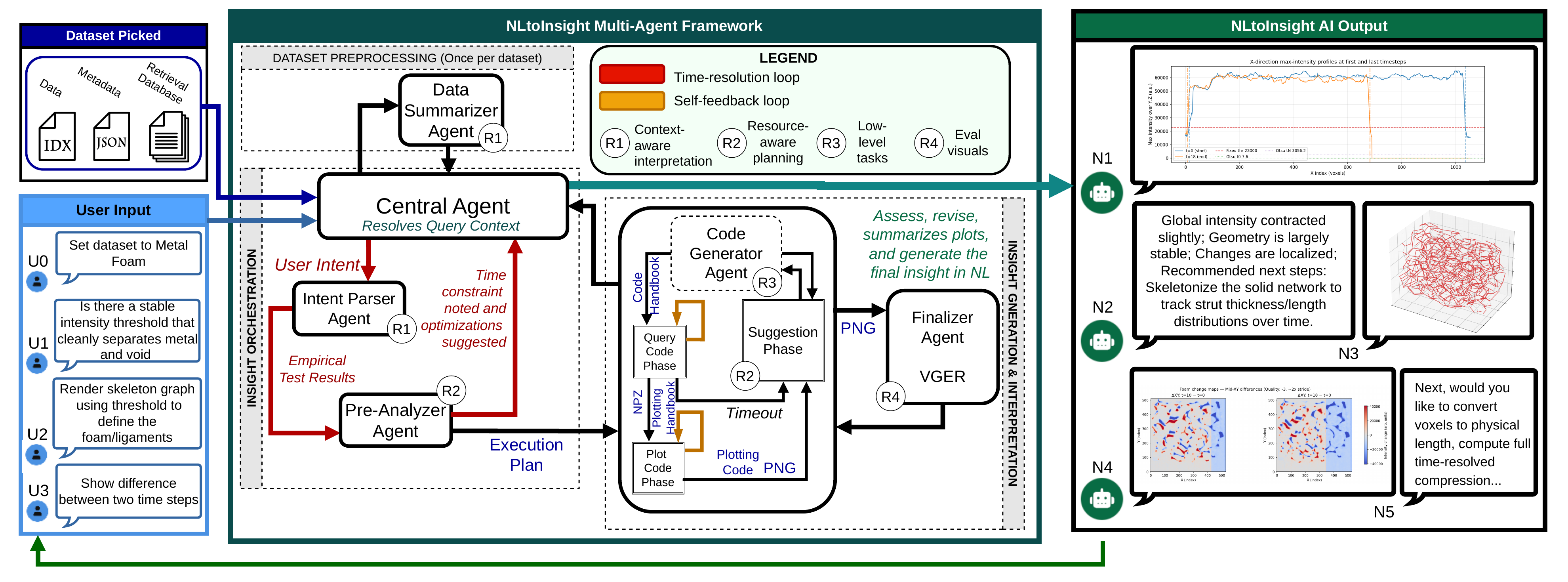}
\caption{The framework for our NLtoInsight multi‑agent system, which uses user–AI interactions for visualizing petascale datasets (requirements R1–R5; Section~\ref{sec:req}). First, the Data Summarizer Agent processes dataset metadata to generate a summary before user queries begin. A time‑constraint resolution loop (red arrows) coordinates the Central Agent, Intent Parser Agent, and Pre‑Analyzer Agent to produce a resource-aware execution plan. The optimized execution plan and constraints passed to the Code Generator Agent, which iterates through Query, Plot, and Suggestion phases before the Finalizer Agent assesses and refines the results. The Central Agent orchestrates all agents and mediates interactions among data, user, and AI outputs.
}
     \label{fig:MultiAgentOverview}
      \vspace{-2mm}
\end{figure*}

 \vspace{-2mm}
 
\section{Our Methodology}
\label{sec:req}

From our long-standing collaborations and feedback from domain scientists~\cite{chess,panta2024web, ScalableClimate}, we have learned 
that the volume and complexity of large datasets make them difficult to explore and visualize. Domain scientists often depend on specialized data visualization teams to build custom pipelines. This creates a scientific bottleneck with slow data transfer, goal explanation, parameter tuning, and result generation, which delay insight and increase the time and computation expense. %
The scale of the data demands numerous interdependent choices; a single poor parameter choice in existing workflows can waste hours of computation on an uninformative result.

We define the following five requirements for our framework in an effort to address domain scientists' pain points transitioning from data input to data insight:

\noindent{\bf R1. Context-aware query interpretation.} 
The system needs to develop a context through metadata and related literature to understand the characteristics of the data, properly interpret user directives, and translate them into actionable plans. 

\noindent{\bf R2. Resource-aware execution planning.}
The system must make informed decisions that include estimates of the resources (such as time, memory, and cost) needed. It should notify the user of acceptable quality trade-offs before execution. On a personal computer, memory is fixed, whereas the wait time for data access and computation can be traded against fidelity; we therefore treat execution time as a constraint.

\noindent{\bf R3. Convert high-level requests into low-level tasks.}
The system must reliably translate abstract natural-language goals into executable code while preventing AI hallucinations and task drift.

\noindent{\bf R4. Visual quality assessed before delivery.}
To avoid the bottleneck of fixing flawed visualizations, the system must check rendered figures for interpretability  before delivery.

\noindent{\bf R5. Insight Exploration.}
The system must connect conversational flow to the visual output by providing documentation of its approach, listing key findings, error bounds, and limitations of the exploration task under resource constraints.

Based on the design requirements discussed above, we design NLtoInsight as an LLM-powered Multi-agent framework. 
In subsequent sections, we provide a detailed description of the architecture, core components, and implementation details.

\vspace{-2mm}
\subsection{NLtoInsight Framework Architecture Overview} \label{sec:overview}
Data exploration using NLtoInsight is performed in three stages: \emph{dataset preprocessing}, \emph{insight orchestration}, and \emph{insight visualization and interpretation}. As shown with gray box labels in Figure~\ref{fig:MultiAgentOverview}, this structure separates the one-time dataset preparation from repeated user interaction. 

NLtoInsight employs role-based automation~\cite{tran2025multi} with a multi-agent architecture illustrated in Figure~\ref{fig:MultiAgentOverview}. Our \emph{dataset preprocessing} stage is accomplished by the {\bf Dataset Summarizer Agent}.  Our \emph{insight orchestration} is coordinated by a {\bf Central Agent}, which routes information to the  {\bf Intent Parser Agent} and {\bf Pre-analyzer Agent}. Our \emph{insight visualization and interpretation} stage includes the  {\bf Code Generator Agent}  and {\bf Finalizer Agent}. All agents use the same LLM family (GPT-5 in our experiments) and operate through role-specific system prompts, runtime inputs, and programmatic toolkits. We separate the roles so that each prompt carries only the context its task needs, allowing for expensive data reads and inexpensive plot revisions to be retried independently; Section~\ref{sec:eval-technical} compares this design with a single-agent baseline that has the same inputs. 

\textbf{Dataset preprocessing.} 
For each new dataset, we prepare three resources that supply the context required by the multi-agent workflow: (1) a metadata JSON file describing the dataset’s variables and their spatial and temporal dimensions; (2) an optional retrieval database of scientific documents from the dataset’s application domain; and (3) empirical measurements of execution-time and error-bound trade-offs across levels of detail. This preparation is performed once per dataset and reused across sessions. Running the tests to collect the empirical measurements took 15 hours for NASA LLC2160, 3 hours for Open-Cell Foam, 2.5 hours for TI25NB\_22, and 30 minutes for NEX-GDDP-CMIP6. The runtime of these tests is due to the large size and multidimensionality of the datasets, as well as the remote read time required to access them (Section~\ref{sec:paa}). Onboarding a new dataset, therefore, requires hours of unattended computation before the first query, after which every query and user reuses the results. The Dataset Summarizer Agent creates a summary context using resources from the first stage and saves it to disk for subsequent interactions.

\textbf{Insight orchestration.} 
For each NL query on a selected dataset, the Central Agent coordinates a multi-agent workflow. The pipeline starts with the Central Agent, which resolves the conversational context and then routes the query to the Intent Parser to classify the user's request (Section~\ref{sec:ds_ipa}). For requests the Intent Parser identifies as requiring data analysis, the Central Agent forwards the original query, its intent, and the dataset context to the Pre-Analyzer Agent. Using the empirical test results from dataset preprocessing, the Pre-Analyzer produces a resource-aware execution plan for downstream insight generation.

\textbf{Insight visualization and interpretation.} The Code Generator Agent in NLtoInsight implements the execution plan as low-level tasks for data access, code generation, visualization, and textual insights. The Finalizer Agent reviews generated visualizations and, when necessary, triggers a revision of the visualizations before writing a human-readable textual explanation that connects scientific interpretation to the generated visualizations. The Central Agent receives results from the Finalizer and displays them on screen for users to explore insights.
Next, we discuss how we built each agent and how they meet the previously established requirements. 
 
\vspace{-2mm}
\subsection{Multi-Agent Design}
\vspace{0.5\baselineskip}
{\noindent \bf  Dataset Summarizer and Intent Parser Agent.}\label{sec:ds_ipa} 

To make a context-aware interpretation of the user query (\textbf{R1}) before proceeding to deeper analysis, we design the two agents.
The Dataset Summarizer agent performs one-time dataset onboarding. Per dataset, the agent receives the dataset metadata and relevant scientific documents. We picked a small set of documents for each dataset (its own documentation, studies that used it, and domain standards), because focused corpora ground LLMs better than broad ones~\cite{vaghefi2023chatclimate}\cite{shi2023distracted}. The documents are indexed in a FAISS vector store~\cite{johnson2019billion} using OpenAI embeddings~\cite{OpenAIChatGPTDoc}. Using the metadata, the agent constructs a dataset-specific retrieval query, retrieves relevant excerpts, and applies Retrieval-Augmented Generation (RAG)~\cite{rag} to produce a summary for downstream query interpretation.

The FAISS index and generated summary are saved and reused in subsequent sessions rather than regenerated for each user query. The summary primarily grounds the Intent Parser and other downstream agents, but it can also be presented to the user via the interface upon request. An example is provided in the supplemental material.

Next, when a user submits a query about a dataset, the Intent Parser Agent classifies the query into one of four intents. A \emph{particular} query asks for specific analysis on the selected dataset and is routed to the Pre-Analyzer Agent (Section~\ref{sec:paa}); a \emph{help} query asks about the dataset itself or for suggestions and is answered directly using the dataset summary from the Data Summarizer Agent; an \emph{unrelated} query falls outside the dataset's context and is declined with an explanation of what the dataset can answer; and an \emph{exit} query ends the session. \emph{particular} queries reach the Pre-Analyzer and incur the cost of execution planning and code generation.

\vspace{0.5\baselineskip}
{\noindent \bf  Pre-Analyzer Agent.}\label{sec:paa}
 
Per user query, the Pre-Analyzer develops a resource-aware execution plan (\textbf{R2}) that determines what to analyze, how to perform the analysis, and adapts the plan when resource constraints rule-out the user's original approach.
The Pre-Analyzer operates in three sequential steps: \textit{parameter extraction}, \textit{execution time estimation}, and \textit{time resolution negotiation}.

\textbf{Step 1: Parameter extraction.} The first step identifies the region of interest, time range, required variables, and one of five supported operation types: aggregation, temporal analysis, spatial analysis, multivariable analysis, or threshold scan. The operation type determines the compute-overhead factor used in Step~2.
With parameters clearly identified, the Code Generator can later perform the analysis without ambiguity by converting underspecified natural language into a concise, ready-to-use execution plan (an example of detailed parameters can be found in the supplemental material).

\textbf{Step 2: Execution time estimation}. Given the extracted parameters, the agent estimates the execution time to read, analyze, and visualize the data using an empirically grounded runtime estimation model before any operations are performed.
We derive our runtime estimation model from observed performance data of various configurations that are defined by resolution level and data subset. Since our example datasets are stored in the OpenVisus IDX format~\cite{pascucci2012visus}, the selected resolution levels are linked to the bitwise multiresolution encoding of the index hierarchy and are saved as the parameter Q (Quality). For example, one of the 3D datasets supports up to 21 bits of resolution reduction, with each bit reducing one dimension. Our initial tests showed that very coarse settings beyond $Q=-15$ produced unacceptably degraded results. For each dataset, we store all configurations and trials in a single CSV file. Each configuration is defined by: 
\begin{itemize}
    \item for spatial subset, we choose the area subset first \{1/3, 1/2, 2/3, 1\}, where 1 = full area, and then, only for 3D datasets, take a subset of depth \{surface, half, full\};
    \item for 3D datasets, $Q \in \{0,3,6,9,15\}$ and for 2D datasets, $Q \in \{0,2,4,6,8,12\}$, where $Q=0$ is full resolution;
    \item for each configuration, read one randomly selected  timestep and execute data read 10 times;
    \item record read time, absolute read points, and errors relative to full resolution as CSV. 
\end{itemize}

Our empirical benchmarks reveal three key patterns: (1) read time grows consistently with the number of fetched data points ($pts$); (2) spatial subsets lose predictive power at coarser resolutions; and (3) caching effects necessitate averaging repeated runs for stability (detailed in the supplemental material).
Based on these observations, the agent converts the region of interest extracted in Step~1 into $pts$, the number of data points the query would read at full resolution, and uses it with the resolution level ($Q$) to predict single-timestep read times via a fitted power-law model:
\[
T_{\text{base}}(Q, pts) = a_Q \cdot pts^{b_Q},
\]
where $a_Q$ and $b_Q$ are scaling constants and scaling exponents which are learned once from empirical benchmarks for a dataset and cached.

For a query involving multiple variables ($N_{\text{vars}}$) and multiple timesteps ($N_{\text{steps}}$), the predicted read time becomes:
\[
T_{\text{read}}(Q) = T_{\text{base}}(Q, pts)\cdot N_{\text{vars}}\cdot N_{\text{steps}}.
\]

We use a linear timestep factor because we observed that multi-timestep reads scaled approximately linearly.
After predicting the read time, the agent infers an overhead multiplier $O_{max}$ from the requested operation and computes the total query execution time, $T_{\text{exec}}(Q) = T_{\text{read}}(Q) \times O_{max}$.

The agent produces a compact \emph{Q-table} for the user query that includes estimated execution time, expected computation memory usage, and error bounds (RMSE) for each candidate quality level. In Step 3, the agent reports the predicted execution time to the user at the maximum resolution possible within the user's computational resource constraints $T_{exec}(Q_{init})$, and then initiates negotiation. 

\textbf{Step 3: Time resolution negotiation}. 
Based on the predicted execution time, the user may want to impose a time budget. Therefore, we design a negotiation loop in which the Pre-Analyzer Agent presents its predicted runtime, and the user either accepts it or specifies a time budget. 

\begin{figure}[tp]
\centering
\resizebox{\columnwidth}{!}{%
\setbox0=\hbox{\sffamily\scriptsize\bfseries\includegraphics[height=0.38cm]{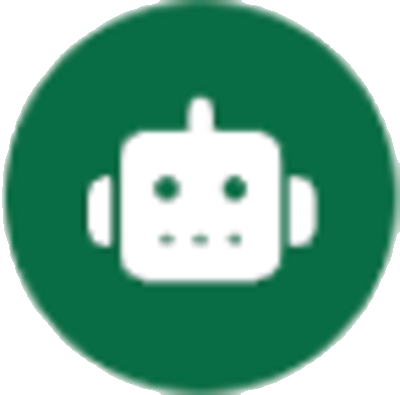}\,Select best feasible strategy}%
\ifdim\wd0>3.5cm \edef\algow{\the\dimexpr\wd0+4pt\relax}\else\def\algow{3.6cm}\fi%
\begin{tikzpicture}[
    node distance=0.4cm and 0.5cm,
    font=\sffamily\scriptsize,
    base/.style={rectangle, rounded corners, draw=black, minimum width=1.6cm, minimum height=0.6cm, text centered, align=center},
    decision/.style={diamond, aspect=1.4, draw=black!60!green, thick, fill=white, minimum width=1.8cm, minimum height=0.6cm, text centered, align=center, inner sep=0pt},
    endpoint/.style={rectangle, rounded corners, draw=black!60!green, fill=black!60!green, text=white, minimum width=1.8cm, minimum height=0.6cm, text centered, align=center, font=\sffamily\scriptsize\bfseries},
    arrow/.style={thick, -{Latex[scale=0.8]}},
    algohead/.style={rectangle, text width=\algow, align=center, inner xsep=5pt, inner ysep=2pt, font=\sffamily\scriptsize\bfseries},
    algobody/.style={rectangle, text width=\algow, align=left, inner xsep=5pt, inner ysep=3pt},
    lab/.style={font=\sffamily\tiny, inner sep=1.5pt}
]

\newcommand{\stepno}[1]{\tikz[baseline=(c.base)]\node[circle, draw, inner sep=0.6pt, font=\sffamily\tiny\bfseries] (c) {#1};}

\node (inp) [base] at (0,0) {Input\\$t_{b},\,T_{exec}$};
\node (d1)  [decision] at (2.35,0) {$T_{exec}(Q_{init})$\\$\le t_{b}$?};
\node (body) [algobody] at (6.05,-0.35) {%
    \stepno{1}~Domain-informed spatial cut\\[2pt]
    \stepno{2}~Highest-quality $Q$\\[2pt]
    \stepno{3}~Temporal subsample $N$};
\node (head) [algohead, anchor=south] at (body.north) {%
    \includegraphics[height=0.38cm]{TVCG/figs/icons/agent_icon.png}\,Select best feasible strategy};
\begin{scope}
\clip [rounded corners] (head.north west) rectangle (body.south east);
\fill [black, fill opacity=0.08] (head.north west) rectangle (head.south east);
\end{scope}
\draw [thick, rounded corners] (head.north west) rectangle (body.south east);
\draw [thick] (head.south west) -- (head.south east);
\node (d2) [decision] at (9.9,0) {$T_{exec}(Q)$\\$\le t_{b}$?};

\node (maxres) [endpoint] at (2.35,-2.1) {Max Res ($Q_{init}$)};
\node (strat) [endpoint, text width=3.1cm, inner sep=3pt] at (9.9,-2.1) {Strategy\\[1pt]
    {\fontseries{m}\selectfont Select Quality ($Q$)\\Temporal Subsample ($N$)\\Spatial cut}};

\node (conf) [base, minimum width=2.7cm, minimum height=0.85cm, inner xsep=4pt] at (5.5,-3.95) {%
    \includegraphics[height=0.5cm]{TVCG/figs/icons/agent_icon.png}\ \parbox{2.0cm}{\centering Confirm strategy\\with user}};
\node (code) [base, minimum width=2.9cm, minimum height=0.85cm, inner xsep=4pt] at (9.9,-3.95) {%
    \includegraphics[height=0.5cm]{TVCG/figs/icons/agent_icon.png}\ \parbox{1.95cm}{\centering Code Generator\\Agent\,{\setlength{\fboxsep}{1pt}\fbox{\ttfamily\tiny</>}}}};

\draw [arrow] (inp) -- (d1);
\draw [arrow] (d1.east) -- node[above=1.5pt, lab] {No} (body.west |- d1.east);
\draw [arrow] (d1) -- node[right, lab] {Yes} (maxres);
\draw [arrow] (body.east |- d2.west) -- (d2);
\draw [arrow] (d2) -- node[right, lab] {Yes} (strat);
\draw [arrow] (d2.north) |- ($(head.north)+(0,0.3)$) -- (head.north);
\node [lab, above] at ($(head.north)!0.5!(d2.north |- head.north)+(0,0.3)$) {No (iterate)};
\draw [arrow] (maxres.south) |- ($(conf.north)+(0,0.3)$) -- (conf.north);
\draw [arrow] (strat.south) |- ($(conf.north)+(0,0.3)$) -- (conf.north);
\draw [arrow] (conf) -- node[above=1pt, lab, inner sep=1pt] {\raisebox{-0.5\height}{\includegraphics[height=0.36cm]{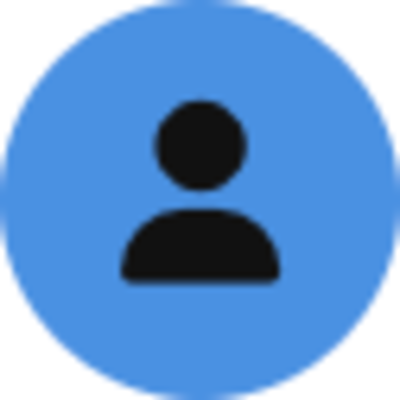}}\,\parbox[c]{0.95cm}{\raggedright Approve /\\Modify}} (code);
\end{tikzpicture}
} %
\caption{Pre-Analyzer's time-resolution negotiation workflow.}
\label{fig:time_negotiation_horizontal}
\vspace{-1mm}
\end{figure}

Let $t_{\text{b}}$ be the user-specified time budget. Based on $t_{\text{b}}$, the agent follows the strategy as shown in Figure~\ref {fig:time_negotiation_horizontal}. It reduces the spatial extent if the domain context allows, then the quality level $Q$, then the temporal extent, until the request fits within $t_b$.
Then the reductions and accuracy trade-off are communicated to the user for final approval, and upon acceptance, they are sent to the Code Generator Agent as an execution plan to support downstream computation. In this way, the Pre-Analyzer transforms a user query into a \emph{resource-aware execution plan}, balancing fidelity, runtime, and expected accuracy before incurring the cost of expensive analysis.

\vspace{0.5\baselineskip}
{\noindent \bf Code Generator Agent.}\label{sec:codegen}

The Code Generator Agent implements the Pre-Analyzer's execution plan as two phases: \textit{Query Code Phase} and \textit{Plot Code Phase}, in which the LLM generates and executes code in a sandbox (\textbf{R3}). 
The Code Generator separates the two phases because querying large datasets costs far more than plotting them. This also lets each phase iterate independently; an unsatisfactory plot can be regenerated without re-reading the source data.

\textbf{Query Code Phase.} In this phase, the Code Generator Agent writes code to retrieve and analyze the data specified by the Pre-Analyzer and saves the results to a NumPy NPZ file. For each query, the Code Generator Agent performs semantic retrieval from \emph{code handbooks} that we wrote from open-source documentation on example data formats. The handbooks provide general data-access patterns, temporal-conversion utilities, and instructions for saving results. Guided by a role-based agentic prompt, the LLM uses these patterns to generate code for the query-specific computational operations. Over time, successful query codes are saved locally and are included in the semantic-retrieval collection as examples for subsequent queries to guide new code generation.

\textbf{Plot Code Phase.}
In this phase, the Code Generator Agent first reads the NPZ file produced in Phase 1 and a \emph{plotting handbook} we wrote which contains NPZ data access templates and package usage guidelines. Guided by a role-based agentic prompt, it generates plotting code for 2 to 5 visualizations based on the user's natural-language query. %
We found the plotting handbook necessary because the LLM exhibited unstable behavior, including import errors, inconsistent package selection, and incorrect array orientation. To reduce these failures, the Plot Code Phase is restricted to a bounded set of scientific Python packages. The final visualizations are to be saved as static images (PNG). 

\textbf{Self-feedback loop.}
Although the handbooks reduce failure rates, LLM-generated code may still require iterative repair. We therefore use a bounded self-feedback loop of at most five attempts, in which execution errors captured from standard error are returned to the LLM for correction. The five-attempt limit is a practical implementation choice that balances opportunities for error recovery against added latency. In addition, in the Query Code Phase, underestimating execution time can trigger a timeout. In that case, there is an optional \textbf{Suggestion Phase} in which the agent produces 2 lower-cost alternative strategies to try in the Query Code Phase. The user can choose one of these alternatives, and the Code Generator rewrites the query code to fit the time budget.
These alternatives may narrow the requested extent or simplify the analysis, and they are never applied without the user's approval.

\vspace{0.5\baselineskip}
{\noindent \bf Finalizer Agent}

We designed a Finalizer Agent that evaluates and revises generated visualizations before writing the insight summary, thereby satisfying \textbf{R4} and \textbf{R5}. The Finalizer uses GPT-5's multimodal capabilities to assess the rendered plots themselves. 

\textbf{Visualization Scoring and Revision.}
The Finalizer evaluates each rendered plot using a 5 dimension Vision-Guided Evaluation Rubric (VGER) inspired by previous work on visualization assessment~\cite{cabouat2024previs}:
 
\noindent \textit{Understandability:} Plot types match the user's question; a viewer immediately infers what the figure shows from its title variables and overall composition;

\noindent \textit{Layout Clarity:} Readability and presence of axes, legends, and colorbars; labels with physical units;  avoid overlapping text or visually cluttered composition;
    
\noindent \textit{Spatial Context Correctness:} Data shown with an appropriate reference frame, correct orientation with dataset context; 
    
\noindent \textit{Data Readability:} Visually distinguishable important values and patterns, including appropriate color scaling, treatment of masked values, and preservation of salient structures such as boundaries, gradients, or anomalies;
    
\noindent \textit{Relevance/Completeness:} Plots fully address the user query by representing all requested variables, time ranges, and comparisons; at least one visualization directly answers the core analytical question.

Scoring is performed by the Finalizer agent. The Finalizer receives the original user query, the dataset context, the Code Generator's plotting code and visualizations, and a prompt instructing it to evaluate them using the VGER criteria. For each dimension, the Finalizer assigns a score from 1 to 10, returns an average score, records strengths and weaknesses, and identifies specific revisions. The Finalizer revises the plot code when the average VGER score is below 8, or when any single dimension falls below 8. The revised plots are rendered from the cached NPZ results so a revision never reloads the full data. The Finalizer revises plots at most twice, and if the scores do not improve, it stops. In our initial phase of development, the average score was 7, despite low individual VGER criterion evaluations. We empirically set the threshold as 8 for GPT-5 in pilot runs; another model may scale differently and would need its own threshold. Section~\ref{sec:vger-human} evaluates these decisions with human judgment.

\textbf{Final Insights.} In NLtoInsight, an \emph{insight} consists of two complementary outputs: visualizations and textual insight. The visualizations consist of the finalized plots after Finalizer evaluation and revision feedback. The textual insight is generated by the agent and is organized into the following components:

\noindent \textit{Approach:} Reasoning behind the selected resolution (quality) level, region, temporal extent, and variables;

\noindent \textit{Key Findings:} Most important numerical summary, such as ranges, extrema, percentiles, etc., and visual patterns, revealed by the analysis;

\noindent \textit{Predicted Accuracy:} Expected fidelity or error bounds due to time-resolution trade-offs;

\noindent \textit{Limitations:} Unexamined dimensions, approximations, or future directions.

\begin{figure}[!t]
\centering
    \includegraphics[width=\columnwidth]{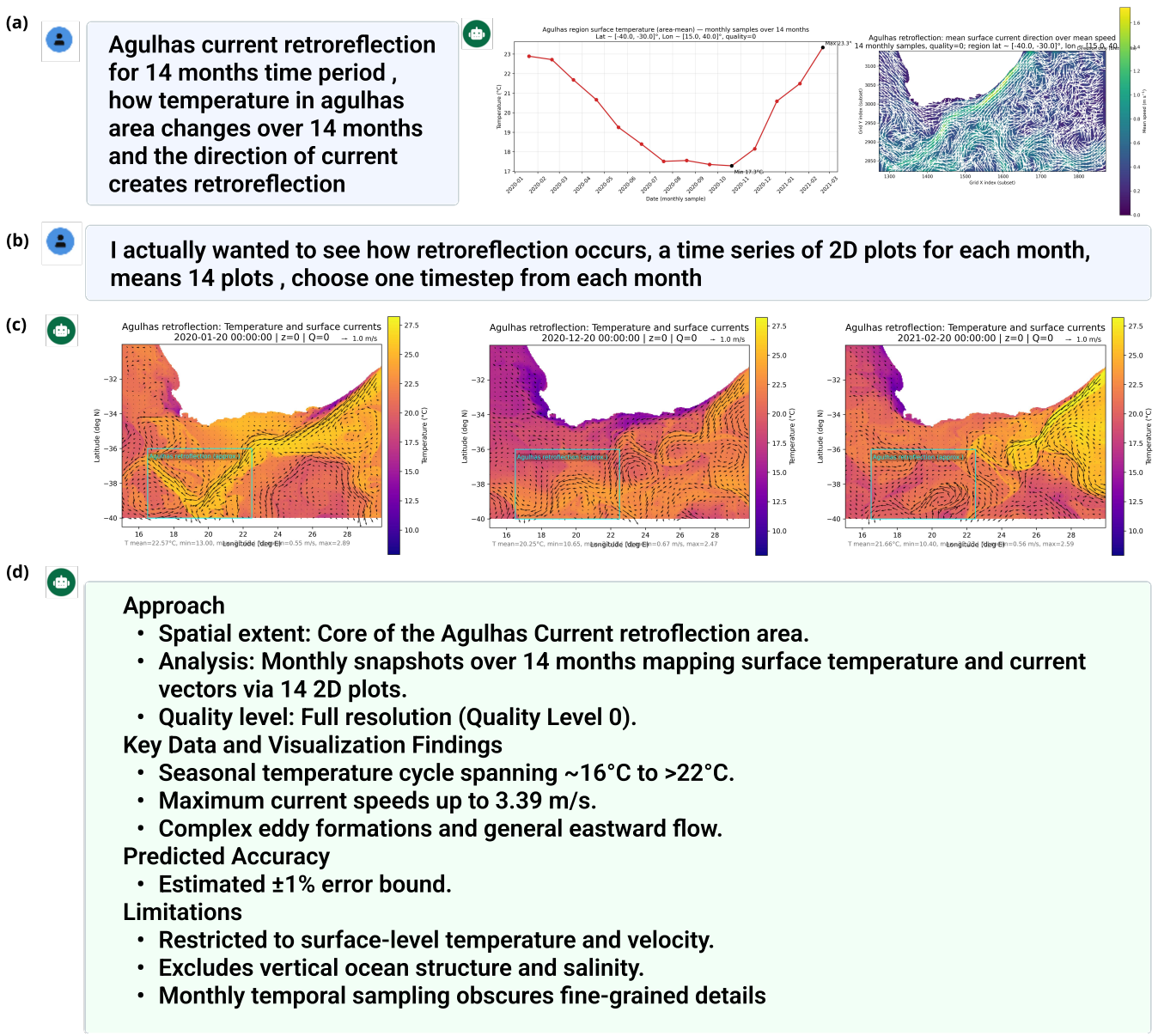}
    \vspace{0.2mm}
    \caption{(a) NLtoInsight's first iteration to generate insight for the Agulhas region~\cite{Lutjeharms2006}, (b) User refines request, (c) Agent addresses the user's specification, regenerates insights, focusing on the retroreflection with temperature heatmaps for the 14 months of interest (3 shown above), (d) an edited version of the textual insights generated by the agent.}
    \label{fig:iterative-revision}
    \vspace{-2mm}
\end{figure}
Our design ensures that users receive a coherent scientific insight that combines visual evidence, numerical context, and explicit disclosure of trade-offs. An example of a final insight output is shown in Figure~\ref{fig:iterative-revision}, and a complete end-to-end example with structured LLM responses is provided in the supplemental material. 
\vspace{-3mm}
\subsection{Interactive Interface}
We design a user interface for NLtoInsight using Vanilla JS~\cite{VanillaJS} and serve it via a Flask app~\cite{FlaskDocs}, which communicates with the backend via REST APIs. As shown in Figure~\ref{fig:ui}, the interface comprises five main panels: (A) the Chat Panel, (B) the Code Panels, (C) the Visual Insight Panel, (D) the Status Bar Panel, and (E) the System Logs and Token Usage Panels.

Panel~A captures the conversation between the user and the Central Agent. Panel~B lets users inspect the code from the Code Generator Agent. Panel~C displays all the initially generated and revised visualizations. Panel~D monitors progress by recording individual agents' step completions and code execution durations in real time. Panel~E displays intermediate agent responses, token consumption metrics, and system logs, providing transparency into the strategies behind the pipeline.

For developing each agent, we integrate OpenAI API clients~\cite{OpenAIChatGPTDoc} through the LangChain framework~\cite{LangChainDocs, langchain} and REST API calls connect them to the interface. NLtoInsight generates and persists artifacts, including code, plots, and summaries, on disk for future reference.

\vspace{-3mm}
\subsection{Memory Management}

Large dataset exploration tasks require memory management to reduce repetitive tasks to some extent. NLtoInsight maintains a conversational history across multiple turns as short-term memory, including user queries and all generated responses and outputs, where the Central Agent reuses those responses based on heuristics defined in the system prompt. The Central Agent uses RAG to retrieve relevant prior results and combines the retrieved context with these heuristics. The heuristic identifies a query as \textit{Identical} when it matches any previously issued request exactly, in which case cached results are returned directly without re-running the pipeline. For certain follow-up queries (e.g., simple statistical questions that can be derived from previously computed results), the agent reuses fragments of existing analysis outputs, which it calls \textit{Reusable}. In other cases, when a user request is completely unrelated to any previously generated responses, a \textit{Not Reusable} path is triggered. \textit{Reusable} and \textit{Not Reusable} queries goes through full pipeline of the framework.
Downstream agents (e.g., Pre-Analyzer, Code Generator) do not maintain any independent memory; instead, they operate on the context generated by the Dataset Summarizer at the beginning.

\vspace{-2mm}
\providecommand{\todo}[1]{\textcolor{red}{\textbf{[#1]}}}
\providecommand{\qt}[1]{\textit{``#1''}}

\newcommand{\NLrate}{76.2}
\newcommand{\NLcilow}{72.0}
\newcommand{\NLcihigh}{80.5}
\newcommand{\NLcorrect}{269}
\newcommand{\NLcorrectpct}{76.2}
\newcommand{\NLwrong}{78}
\newcommand{\NLwrongpct}{22.1}
\newcommand{\NLomitted}{1}
\newcommand{\NLomittedpct}{0.3}
\newcommand{\NLundelivered}{0}
\newcommand{\NLundeliveredpct}{0.0}
\newcommand{\NLgrounding}{5}
\newcommand{\NLgroundingpct}{1.4}
\newcommand{\NLcodefail}{39}
\newcommand{\SArate}{56.4}
\newcommand{\SAcilow}{51.3}
\newcommand{\SAcihigh}{61.5}
\newcommand{\SAcorrect}{199}
\newcommand{\SAcorrectpct}{56.4}
\newcommand{\SAwrong}{82}
\newcommand{\SAwrongpct}{23.2}
\newcommand{\SAomitted}{41}
\newcommand{\SAomittedpct}{11.6}
\newcommand{\SAundelivered}{31}
\newcommand{\SAundeliveredpct}{8.8}
\newcommand{\SAgrounding}{0}
\newcommand{\SAgroundingpct}{0.0}
\newcommand{\SAcodefail}{62}
\newcommand{\FindingN}{353}
\newcommand{\PreservationGap}{19.8}
\newcommand{\ForecastN}{72}
\newcommand{\NLtimewithin}{40}
\newcommand{\SAtimewithin}{20}
\newcommand{\NLclosestwithin}{53}
\newcommand{\NLclosestfold}{1.2}
\newcommand{\NLshownfold}{1.8}
\newcommand{\NLratiomed}{0.93}
\newcommand{\NLratiogsd}{1.9}
\newcommand{\NLratioiqrlo}{0.63}
\newcommand{\NLratioiqrhi}{1.03}
\newcommand{\SAclosestwithin}{28}
\newcommand{\SAclosestfold}{3.1}
\newcommand{\SAshownfold}{3.3}
\newcommand{\SAratiomed}{0.35}
\newcommand{\SAratiogsd}{4.0}
\newcommand{\SAratioiqrlo}{0.17}
\newcommand{\SAratioiqrhi}{1.06}
\newcommand{\CompN}{110}
\newcommand{\CompQN}{23}
\newcommand{\CompSameN}{65}
\newcommand{\CompSameIn}{61}
\newcommand{\CompTimeN}{45}
\newcommand{\CompTimeIn}{27}
\newcommand{\QBoundIn}{39}
\newcommand{\QBoundOut}{21}
\newcommand{\QBoundOutZero}{28}
\newcommand{\QBoundNoComp}{0}
\newcommand{\QBoundNoLimit}{0}
\newcommand{\SAboundN}{6}
\newcommand{\BoundN}{10}
\newcommand{\BoundQueryN}{4}
\newcommand{\BoundMaxRatio}{2.1}

\section{Evaluation}
\label{sec:eval}

\begin{table}[!t]
\caption{The size, resolution, number of time steps
(\emph{Steps}), number of variables (\emph{Var.}) and source of the four datasets used for evaluation. We refer to each dataset by name in bold.}
\centering
\scriptsize
\setlength{\tabcolsep}{3pt} %
\renewcommand{\arraystretch}{1.1}

\resizebox{\columnwidth}{!}{
\begin{tabular}{p{2.4cm} l l r c p{4.0cm}}
\toprule
\textbf{Dataset} & \textbf{Size} & \textbf{Resolution} & \textbf{Steps} & \textbf{Var.} & \textbf{Description} \\
\midrule

\textbf{DYAMOND}\newline NASA LLC2160
& 1.8 PB
& $8640\times6480\times90$
& 10k
& 5
& DYAMOND ocean simulation at NASA NAS~\cite{stevens2019dyamond}; available via SciVis'26~\cite{sciviscontest2026}, NSDF/OSDF~\cite{panta2024web}.
\\

\textbf{NEX-GDDP-CMIP6}
& 11 TB
& $1440\times600$
& $>$55k
& 9
& Global daily climate projections (1950--2100)~\cite{cimp6}, CMIP6 SSP scenarios; available via SciVis'26~\cite{sciviscontest2026}. \\

\textbf{Foam}\newline Open-Cell Foam
& 78 GB
& $1055\times1024\times1024$
& 19
& 1
& 3D X-ray CT of metallic foam under compression~\cite{steve}. \\

\textbf{CHESS}\newline TI25NB\_22
& 6 GB
& $2048\times2048\times366$
& 1   %
& 1
& 3D X-ray imaging from CHESS ID3A beamline under compression~\cite{chess}. \\

\bottomrule
\end{tabular}
}

\label{tab:datasets}
\end{table}

We evaluate NLtoInsight's ability to deliver scientific insights for large scale datasets.
All experiments were performed on four large scale datasets and on a MacBook M2 with 8GB of RAM. A detailed description of the four datasets used for evaluation, collected from publicly available sources, is provided in Table~\ref{tab:datasets}. Additionally, each dataset undergoes the preprocessing step described in Section~\ref{sec:overview}. All preprocessing files are available in the supplemental material. The user study and the human evaluation of VGER were approved by the University of Utah Institutional Review Board (IRB 00196245), and all participants gave consent. 

\vspace{-1mm}
\subsection{Technical System Evaluation}
\label{sec:eval-technical}

In this section, we measure the robustness of our framework design through pipeline completion rates, forecast accuracy, and insight validity across 88 natural language queries.

{\bf \noindent Experiment Design}
\label{sec:eval-protocol}

We assembled a corpus of 88 natural-language queries to ask each system: 23 for Foam, 23 for NEX-GDDP-CMIP6, 29 for DYAMOND, and 13 for CHESS. The queries are literature-motivated analyses from published research in each dataset's respective domain.

\begin{figure*}[!t]
\centering
\begin{minipage}[t]{0.405\textwidth}\vspace{0pt}\centering
\includegraphics[width=\linewidth]{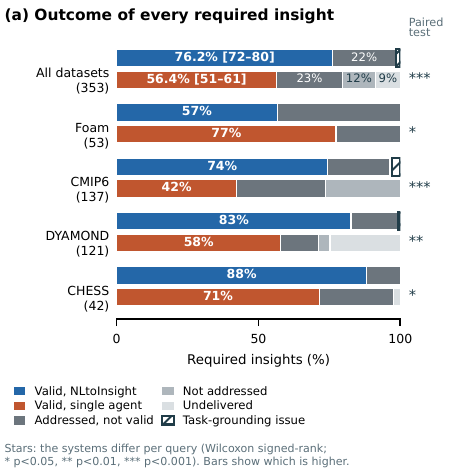}
\end{minipage}\hfill
\begin{minipage}[t]{0.585\textwidth}\vspace{0pt}
{\small\textbf{(b) Validity by insight category}}\\[1pt]
{\scriptsize\setlength{\tabcolsep}{2pt}\renewcommand{\arraystretch}{1.9}\setlength{\fboxsep}{1.5pt}
\begin{tabular}{@{}>{\raggedright\arraybackslash}p{2.55cm}>{\raggedright\arraybackslash}p{4.65cm}cc@{}}
\toprule
\textbf{Category} (n) & \textbf{Validity criterion} & \textcolor[HTML]{2467A8}{\textbf{NLtoInsight}} & \textcolor[HTML]{C4702B}{\textbf{Single agent}} \\
\midrule
Value (direct/derived) (68) & Within 10\% of the reference~\cite{moriasi2007model} & \colorbox[HTML]{6B96C4}{\makebox[1.0cm]{\textcolor{white}{\textbf{65\%}}}} & \colorbox[HTML]{E9BA8C}{\makebox[1.0cm]{\textcolor{black}{\textbf{49\%}}}} \\
Filtering (1) & Same set; Jaccard $\ge0.5$~\cite{everingham2010pascal} & \colorbox[HTML]{1B4F8A}{\makebox[1.0cm]{\textcolor{white}{\textbf{100\%}}}} & \colorbox[HTML]{A9560F}{\makebox[1.0cm]{\textcolor{white}{\textbf{100\%}}}} \\
Extremum (39) & Same location or time; value within 10\%~\cite{moriasi2007model} & \colorbox[HTML]{507EB0}{\makebox[1.0cm]{\textcolor{white}{\textbf{77\%}}}} & \colorbox[HTML]{E9BC91}{\makebox[1.0cm]{\textcolor{black}{\textbf{46\%}}}} \\
Ranking (11) & Same top item or Kendall's $\tau\ge0.5$~\cite{kendall1938new} & \colorbox[HTML]{306199}{\makebox[1.0cm]{\textcolor{white}{\textbf{91\%}}}} & \colorbox[HTML]{EDC7A3}{\makebox[1.0cm]{\textcolor{black}{\textbf{36\%}}}} \\
Range (17) & Distance to the interval within 10\%~\cite{moriasi2007model} & \colorbox[HTML]{93B8DE}{\makebox[1.0cm]{\textcolor{black}{\textbf{47\%}}}} & \colorbox[HTML]{F9E9DA}{\makebox[1.0cm]{\textcolor{black}{\textbf{6\%}}}} \\
Distribution (8) & Same shape or Wasserstein distance $\le5\%$~\cite{villani2009optimal} & \colorbox[HTML]{1B4F8A}{\makebox[1.0cm]{\textcolor{white}{\textbf{100\%}}}} & \colorbox[HTML]{A9560F}{\makebox[1.0cm]{\textcolor{white}{\textbf{100\%}}}} \\
Anomalies (6) & Same detected set & \colorbox[HTML]{4170A5}{\makebox[1.0cm]{\textcolor{white}{\textbf{83\%}}}} & \colorbox[HTML]{D39761}{\makebox[1.0cm]{\textcolor{white}{\textbf{67\%}}}} \\
Cluster (8) & Adjusted Rand index $\ge0.5$~\cite{hubert1985comparing} & \colorbox[HTML]{709AC7}{\makebox[1.0cm]{\textcolor{white}{\textbf{62\%}}}} & \colorbox[HTML]{FBF0E5}{\makebox[1.0cm]{\textcolor{black}{\textbf{0\%}}}} \\
Relationship (10) & Same sign and strength class~\cite{akoglu2018user} & \colorbox[HTML]{4977AB}{\makebox[1.0cm]{\textcolor{white}{\textbf{80\%}}}} & \colorbox[HTML]{ECC39C}{\makebox[1.0cm]{\textcolor{black}{\textbf{40\%}}}} \\
Change direction (53) & Same direction & \colorbox[HTML]{39699F}{\makebox[1.0cm]{\textcolor{white}{\textbf{87\%}}}} & \colorbox[HTML]{C58246}{\makebox[1.0cm]{\textcolor{white}{\textbf{77\%}}}} \\
Spatial pattern (70) & Aligned-map $r>0.8$~\cite{taylor2001summarizing} & \colorbox[HTML]{4171A6}{\makebox[1.0cm]{\textcolor{white}{\textbf{83\%}}}} & \colorbox[HTML]{D89F6B}{\makebox[1.0cm]{\textcolor{white}{\textbf{63\%}}}} \\
Temporal pattern (37) & Series $r>0.8$~\cite{taylor2001summarizing} or same peak/trend & \colorbox[HTML]{5F8BBB}{\makebox[1.0cm]{\textcolor{white}{\textbf{70\%}}}} & \colorbox[HTML]{DFAB79}{\makebox[1.0cm]{\textcolor{black}{\textbf{57\%}}}} \\
Feature presence (25) & Same presence or feature class & \colorbox[HTML]{4977AB}{\makebox[1.0cm]{\textcolor{white}{\textbf{80\%}}}} & \colorbox[HTML]{C27D40}{\makebox[1.0cm]{\textcolor{white}{\textbf{80\%}}}} \\
\midrule
& \hfill Valid (\%) & {\tiny 0}\,\colorbox[HTML]{EDF3FA}{\rule{0pt}{4pt}\hspace{.07cm}}\colorbox[HTML]{D2E1F2}{\rule{0pt}{4pt}\hspace{.07cm}}\colorbox[HTML]{B6CFE9}{\rule{0pt}{4pt}\hspace{.07cm}}\colorbox[HTML]{9BBDE0}{\rule{0pt}{4pt}\hspace{.07cm}}\colorbox[HTML]{7CA5D0}{\rule{0pt}{4pt}\hspace{.07cm}}\colorbox[HTML]{5C89B9}{\rule{0pt}{4pt}\hspace{.07cm}}\colorbox[HTML]{3B6CA1}{\rule{0pt}{4pt}\hspace{.07cm}}\colorbox[HTML]{1B4F8A}{\rule{0pt}{4pt}\hspace{.07cm}}\,{\tiny 100} & {\tiny 0}\,\colorbox[HTML]{FBF0E5}{\rule{0pt}{4pt}\hspace{.07cm}}\colorbox[HTML]{F6E0CB}{\rule{0pt}{4pt}\hspace{.07cm}}\colorbox[HTML]{F0D0B1}{\rule{0pt}{4pt}\hspace{.07cm}}\colorbox[HTML]{EBC097}{\rule{0pt}{4pt}\hspace{.07cm}}\colorbox[HTML]{DFAA78}{\rule{0pt}{4pt}\hspace{.07cm}}\colorbox[HTML]{CD8E55}{\rule{0pt}{4pt}\hspace{.07cm}}\colorbox[HTML]{BB7232}{\rule{0pt}{4pt}\hspace{.07cm}}\colorbox[HTML]{A9560F}{\rule{0pt}{4pt}\hspace{.07cm}}\,{\tiny 100} \\
\bottomrule
\end{tabular}}

\end{minipage}
\caption{Validity of the 353 key insights. (a) Outcome of each key insight, overall (with 95\% bootstrap interval) and by dataset; stars mark the results of paired Wilcoxon signed-rank tests for each query's share of valid insights. (b) Share of valid insights in each of the 13 categories, with the criterion that decides validity (cites the metric or tolerance it follows).}
\label{fig:insight-preservation}
\end{figure*}

\textbf{Insight Inventory.}
Two authors performed open coding~\cite{opencoding} to identify the variables, spatial and temporal scope, and analysis requirements (category, operators, complexity) each query needs, reconciled their codes, and wrote one reference script per query. We ran each script on a 28-core server with 125\, GB of memory at full spatial, temporal, and resolution detail where feasible; some DYAMOND reference scripts would take days to run, so we used a coarse resolution. The scripts are in the supplemental material. We then listed every output of each script as a candidate insight. Two authors independently marked which candidates were important or \emph{key}, meaning the query cannot be answered without them. They disagreed on 69 of 421 candidates (83.6\% agreement, counting candidates both excluded), and resolved every disagreement through discussion.
 The result is an inventory of 353 {\it key insights}, each an atomic, checkable unit~\cite{nenkova2004evaluating} such as a value, direction, ranking, or map pattern. We assign each to one of 13 insight categories from the task taxonomies of Amar et al.~\cite{amar2005low} and Brehmer and Munzner~\cite{brehmer2013multi}; each category has a criterion that determines whether an insight is valid (Fig.~\ref{fig:insight-preservation}b).

\textbf{Run and Measures.}
We compare our multi-agent system against a single-agent baseline to compare how our multi-agent framework differentiates in large-scale data exploration. For each system, we run 88 queries and measure pipeline completion, forecast reliability, and insight validity.

\textit{Single-agent Baseline Design.}
We design a single-agent baseline to plan, code, repair, plot, and write insights in one ReAct loop~\cite{yao2023react}. It uses the same GPT-5 model family as NLtoInsight. The baseline also reasons over the same inputs as NLtoInsight (JSON metadata files, handbooks, and empirical benchmarks) but within a single prompt; it has no deterministic cost model, role handoffs, or VGER loop. It uses the same self-feedback loop and the same Suggestion Phase as NLtoInsight. In case of a code timeout, both systems chose a lower-cost alternative.

\textit{Pipeline completion.}
A run is \emph{answered} if it produces at least one plot and nonempty insight text: \emph{first time} if it needs no recovery, \emph{after recovery} if it succeeds after self-repair or an alternative. We also record on which attempt the query and plot code executed, which additionally gives the rate at which each system uses the self-feedback loop. To compare how much data the two systems read, we estimate the data read for each run, and report it as a share of the data read by the reference script.

\textit{Time forecast reliability.}
For each \textit{answered} run, let $t$ be the measured query-execution time and $\hat t$ the forecast of the system that is closest to it. We report accuracy as the median fold error, $\max(t/\hat t,\hat t/t)$, bias as the median of $t/\hat t$ (values below 1 indicate that the system overestimated the time), and spread as the geometric standard deviation of $t/\hat t$. We use ratios because percentage errors are unstable for short runs and weigh over- and underestimates unequally~\cite{hyndman2006another,tofallis2015better}. We include only queries for which both systems completed the answer, both recorded a forecast of the query-execution time, and no run reused cached data. 

\textit{Insight validation.}
We matched the final text, visual insights, and code output for each run to the corresponding key insight in our Insight Inventory. A validation script checked the insights against the category-specific criteria in Fig.~\ref{fig:insight-preservation}b, such as a numerical tolerance, a pattern correlation of $r > 0.8$, or an adjusted rand index of at least 0.5. We assigned each key insight one of five outcomes (Fig.~\ref{fig:insight-preservation}a). An insight was \emph{valid} when the system addressed it and satisfied its validation criterion. It was \emph{addressed but
not valid} when the system attempted the required analysis, but the generated insight failed the criterion. A \emph{task-grounding issue} meant that the system instead
analyzed the wrong variable, time period, or spatial region. An insight was \emph{not addressed} when the system returned an answer but omitted that key insight. It was \emph{undelivered} when the run produced no insight output. 
We report 95\% bootstrap confidence intervals for the validity rates. To compare systems, we computed each query's proportion of valid key insights and applied a paired Wilcoxon signed-rank test to these proportions. This comparison uses queries as the unit of analysis because key insights from the same query are not independent.

\begin{figure*}[!t]
\centering
\includegraphics[width=\textwidth]{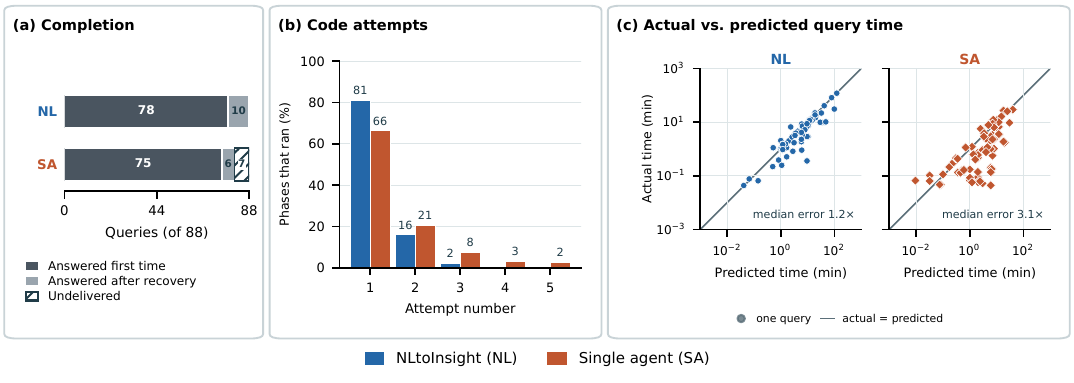}
\caption{Pipeline completion and forecast reliability of NLtoInsight and the single agent on the 88 queries. (a) Completion of Queries in the first submission, answered after recovering from a timeout, or never answered; (b) Percentage of code attempts and entering the self-feedback loop; (c) Forecast versus actual runtime, one dot per query.}
\label{fig:system-overview}
\end{figure*}

{\bf \noindent Results}
\label{sec:eval-results}

\textbf{Pipeline completion.}~NLtoInsight answered 78 of 88 queries on the first submission, while the single agent answered 75. NLtoInsight recovered all 10 remaining queries, whereas the single agent recovered 6 of its 13 (Fig.~\ref{fig:system-overview}a). Similar timeout rates were found in both systems during their first attempt to generate insights. NLtoInsight recovered from all initial failures. In contrast, the single agent recovered from fewer than half of the failures, with the remaining timeout failures being caused by losing context on cost-reduction strategies. NLtoInsight's query and plot code execution succeeded more often on the first attempt. The single agent used the self-feedback loop more frequently and required more repair attempts, with some phases never running (Fig.~\ref{fig:system-overview}b). The single agent performed planning, coding, repair, and interpretation in a single context that grew as the task progressed, whereas each NLtoInsight role received only the context of its phase.
In every dataset, NLtoInsight read a larger chunk of the data compared to the single agent, for example, 50\% against 25\% on DYAMOND and 56\% against 1.2\% on CHESS (supplementary material, Data read). NLtoInsight's Pre-Analyzer chose cost reductions in time, resolution, and region to fit the time limit, and thus the run utilized the available time to read more data. The single agent chose coarser reductions and finished early. The completion advantage does not stem from reading less; reading more data is consistent with the larger share of valid insights that NLtoInsight communicates to the user.

\textbf{Time forecast reliability.}~NLtoInsight's forecasts are off by a median factor of \NLclosestfold{} with a spread of \NLratiogsd{}$\times$, and the measured time is typically \NLratiomed{} of the forecast. The single agent's forecasts are off by a median factor of \SAclosestfold{} with a spread of \SAratiogsd{}$\times$, and the measured time is typically \SAratiomed{} of the forecast (Fig.~\ref{fig:system-overview}c). The single agent, therefore, overestimated the cost. This overestimate led to a larger cost reduction than the time limit required, which risks reduced accuracy. NLtoInsight's stated error limit was observed in all \BoundN{} imaging fields we could check, but only \BoundQueryN{} queries provide such fields, so this result is limited.
 
\textbf{Insight Validity.}~NLtoInsight's results were \textit{valid} for \NLrate\% of the key insights and for the single agent for \SArate\% (Fig.~\ref{fig:insight-preservation}a). The paired test result over the queries confirms this difference ($p<0.001$). The gain comes from coverage and from insight categories that depend on computing the requested quantity over the requested region and period: rankings, extrema, ranges, and clusters (Fig.~\ref{fig:insight-preservation}b). The single agent omitted or failed to deliver a larger share of key insights when the data was larger, whereas both systems returned a similar share of insights that were addressed but incorrect, due to LLMs' biased choices of operations in general. 
Directions and broad distributional statements are most consistently valid for both systems, while ranges and detailed temporal patterns are least valid. These categories differ in difficulty and sample size, so perfect validity in a sparse category does not indicate general reliability.

NLtoInsight produced every key insight in 52 of 88 queries, partially in 31, and in none for 5 (single-agent: 38, 34, and 16). Pattern and direction insights (change direction, spatial pattern, temporal pattern) were valid more often than value and range insights, which carried a numerical tolerance: 81\% of 160 versus 61\% of 85 for NLtoInsight (Fisher exact test, $p=0.001$) and 66\% versus 40\% for the single agent ($p<0.001$). For a DYAMOND query to calculate the surface Rossby number of the Kuroshio Extension in March and September 2020 (Q29), daily sampling retains the broader March distribution and the insight into stronger late-winter activity; however, the reported March exceedance share fell outside the numeric tolerance. A Foam query to analyze the densification onset against the Gibson-Ashby estimate (Q19) similarly retains the no-densification insight and the shape of the density series, while its strain estimate uses the wrong compression axis. We thus assess the validity of each key insight and do not label an entire query as scientifically successful.

\vspace{-3mm}
\subsection{User Evaluation}
\label{sec:userstudy}

We observed how scientists use NLtoInsight to explore four representative datasets, and whether they found the insights it produced helpful or surprising. The study is observational, as in the scenarios of Lam et al.~\cite{lam2012empirical}, in order to evaluate visual data analysis and reasoning of NLtoInsight users.

{\bf \noindent Procedure.}

\begin{figure}[!t]
    \centering
    \includegraphics[width=0.95\columnwidth]{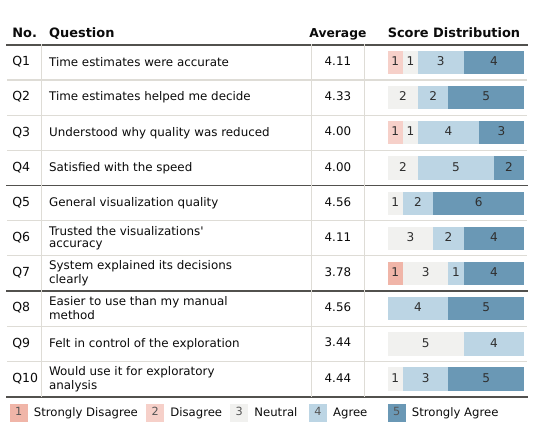}
     \caption{Ratings of NLtoInsight by the nine participants in the questionnaire regarding effectiveness, usability, and impact on large scale data exploration.}
      \vspace{-3mm}
    \label{fig:us-ratings}
\end{figure}

\textbf{Participants.} 
We recruited 10 participants: 3 in climate science, 2 in atmospheric science, 2 in materials science, 2 visualization experts, and 1 in astrophysics. Participants had between less than one year and more than ten years of domain experience. Eight work with large datasets at least monthly, and seven use LLMs for data-related tasks daily or weekly. We conducted the study in three phases. In Phase~1, participants gave consent and completed a background form. In Phase~2, each participant spent $30\pm10$ minutes exploring a dataset of their choice with NLtoInsight. They started by reading the Dataset Summarizer's summary, then asked questions in their own words. Participants stated a time limit during the time-resolution negotiation and explained what they derived from each insight. In Phase~3, participants rated the system and answered an open-ended questionnaire (Fig.~\ref{fig:us-ratings}).

\textbf{Data and analysis.} 
We transcribed Phase~2 screen recordings and linked each message to the system's logs, which include every output of each agent. We excluded P6 from the analysis because P6 did not report any experience in the dataset's domain; P6 would not change any mean rating by more than 0.2 points. We coded the participants' observed interactions with NLtoInsight and their spoken and written remarks, and developed themes following reflexive thematic analysis~\cite{braun2019reflecting}. Participants sent 34 message requests: 21 analytical and 5 non-analytical queries, 5 replies with a time limit, and 3 choices among alternatives proposed after a timeout. 
18 of the 21 analytical requests resulted in visual and text insights, and every participant received at least one.

{\bf \noindent Findings}

\textbf{Previewing large-scale data through reduced-fidelity insights.} Participants needed little prior knowledge of the data or visualization tools to start. P5 mentioned NLtoInsight, \qt{can be very useful for researchers without too much background to explore the specific dataset}; P3 found it \qt{useful for new researchers who are not experts in certain data}, and P4 valued getting \qt{insightful images without learning a new visualization environment}. 

\begin{figure}[!t]
    \centering
    \includegraphics[width=\columnwidth]{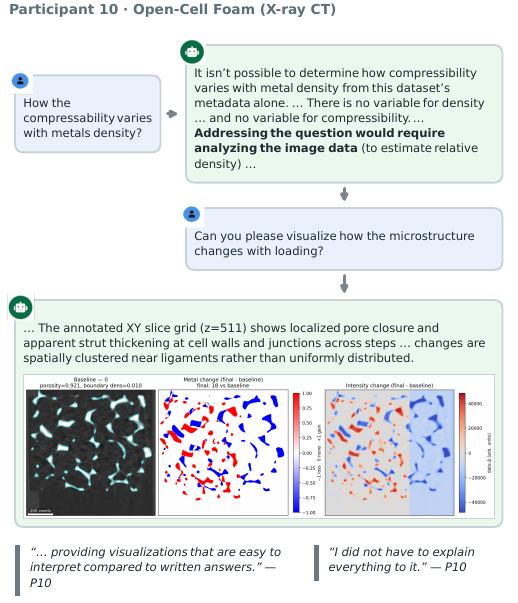}
     \caption{P10, a materials scientist, explores Open-Cell Foam CT data. NLtoInsight reports that the data has no density variable; P10 then asks about microstructure changes under loading and receives plots of where the foam changes. Text is abridged.}
    \label{fig:us-previews}
\end{figure}

\begin{figure}[!t]
    \centering
    \includegraphics[width=\columnwidth]{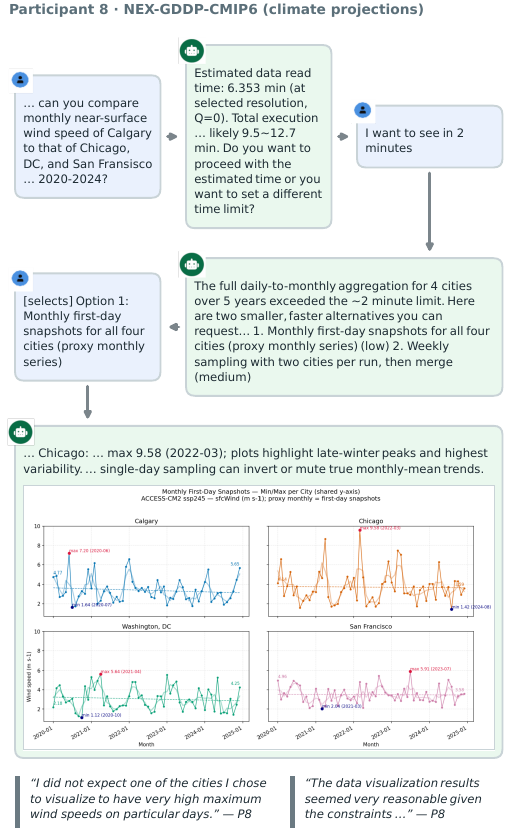}
    \caption{P8 compares wind speeds for four cities in NEX-GDDP-CMIP6. After the cost estimate, P8 sets a two-minute limit that times out, selects the first cheaper alternative, and obtains a comparison highlighting Chicago's maximum.}
    \vspace{-4mm}
    \label{fig:us-estimates}
\end{figure}

NLtoInsight also surfaced insights that domain scientists had not considered. Five of the nine participants said the system revealed something unexpected. P2 saw \qt{patterns and relationships in the data that I wouldn't have noticed on my own}, P7 reported that a spatial map \qt{gave output that I didn't expect to see}, and P8 \qt{did not expect one of the cities I chose to visualize to have very high maximum wind speeds on particular days} (Fig.~\ref{fig:us-estimates}). Two participants used the previews to confirm broader expectations: P3 said, \qt{I was able to confirm several hypotheses}, and P9, who asked about Dhaka's annual temperature trend, said, \qt{the data looked correct from my experience}. The materials scientists found the visual answers useful: P10 valued \qt{visualizations that are easy to interpret compared to written answers}, and P4 valued comparisons that they would otherwise assemble by hand: \qt{I would generate two different plots but the system [gave] me one plot where I can compare both together} (Fig.~\ref{fig:us-previews}).

These requests asked for directions of change and for temporal and spatial patterns, the insight categories that were most consistently valid for NLtoInsight in the technical evaluation (Fig.~\ref{fig:insight-preservation}b). The reductions that made the previews affordable kept trends but lost detail. P9 wrote that temporal sampling \qt{yet helped me understand the trend}, whereas P8 found that the monthly first-day snapshots chosen to meet a two-minute limit were uninformative (\qt{selecting like the first day isn't very insightful}). P3's query to identify lost CHESS frames was run at one-eighth resolution due to a two-minute time budget and found drops near frames 0 and 200, but not the drop at frame 91 that we found in our reference script analysis. These findings resonate with the technical evaluation, where reduced runs gave valid ranges and extrema less often than valid directions of change.

\textbf{Context and resource awareness guide informed decision making.}
In practical use cases, we observe that participants pose tight time budgets (min 2, mean 3.0, max 7 minutes). The time-estimation communication also led participants to revise their queries. P9 reduced a 1950--2100 series query (predicted at 234 to 312 minutes) to the last ten years, P1 narrowed 1980--2025 to 2024--2025 after two timeouts, and P8 accepted a cheaper alternative after a timeout (Fig.~\ref{fig:us-estimates}). When P10 asked how compressibility varies with density, the system reported that the data lacked a density variable, and P10 rephrased the question in terms of changes in microstructure (Fig.~\ref{fig:us-previews}). Compared with their usual workflow, all nine participants rated NLtoInsight easier, six found it faster, and seven found it more flexible. Participants, on average, rated the estimates as accurate and helpful for their decisions; P2 said NLtoInsight \qt{helped set expectations when working with larger datasets}. We observe that timeouts occur more often under tighter time budgets; the system predicted a few seconds for P1's first request, but it timed out. The limit bounds query execution, not the end-to-end wait time; with a short time budget, LLM latency matters, and P3 mentioned, \qt{it would be good if I can specify end-to-end time}.

\textbf{Partial human-in-the-loop analysis.} Participants checked outputs against their own knowledge and against the generated code. P3 opened the generated code to debug a CHESS result, P9 noticed that two attempts returned Calgary instead of Dhaka, and P8 asked for a map to confirm which grid point represented Calgary. Participants valued this visibility: P7 called the system \qt{transparent and not a black box like general LLMs}, and P8 would explore with NLtoInsight and then \qt{review and adjust the code output by the system}. They also wanted more control. P3 asked to \qt{manipulate the code from UI}, P5 asked whether the system shows \qt{any chain-of-thought in this process}, and P8 would verify \qt{how it selects geographic data points, how it calculates aggregates such as mean}. The ratings agree: participants rated control the lowest (3.4) and the clarity of the system's decisions the second-lowest (3.8) (Fig.~\ref{fig:us-ratings}). NLtoInsight therefore supports inspection after each answer, but only partial steering.

\vspace{-4mm}
\subsection{Human Evaluation of VGER}
\label{sec:vger-human}

Three visualization experts who did not develop NLtoInsight, VGER, or this evaluation, and who had 2–10 years of experience with visualization tools, assessed whether VGER’s revisions improved the visualization presentation and whether its final decisions matched their judgments. Validity of insights was evaluated separately in Section~\ref{sec:eval-technical}. To create a 2-part form, we initially sampled 30 queries at random and used 27 after pilot run adjustments. In Part 1, each participant judged 48 original-revised image pairs, choosing ``Plot A is better,'' ``Plot B is better,'' or ``About the same.'' In Part 2, each participant reviewed 79 final images from all 27 queries and, for each query, judged whether its images needed further revision. Final images were the originals for the 8 queries VGER accepted without revision and the last revision round for the other 19. Participants used VGER’s five dimensions as guidance for both assessments; the Finalizer Agent's VGER scores and feedback were hidden, and original-revised image placements were randomized (details in supplementary Sec.~VI).

In Part 1, a majority preferred the revised image in 19 comparisons, judged them as the same in 15, and preferred the original image in 12. For the remaining two comparisons, all three participants selected different responses. The comparisons favoring the original image identify cases where access to earlier iterations could support users’ choice of visualization. In Part 2, participants judged that the final images for 11 of 27 queries needed revision, and VGER agreed that 4 of those 11 queries needed revision. Participants found 16 queries acceptable, whereas VGER requested revision for three of those queries. Table~\ref{tab:vger-alignment} summarizes these four outcomes and illustrates original-revised examples from the study. 
Our findings indicate that VGER triggers beneficial revisions and perceived improvements. However, the findings motivate in-depth research into calibrating VGER’s revision criteria and human review during refinement.

\begin{table*}[!t]
\centering
\caption{Human evaluation of VGER. (a), (b), (c), (d) compare VGER's final decisions with participants' majority judgments (query counts in parentheses). ``(preferred)'' marks the version preferred by the majority of participants in each illustrated pair. Boxes show selected dimension scores, the average score out of 10, and abridged feedback by the Finalizer Agent. Bottom shows average original and final scores across all queries in each case.}
\label{tab:vger-alignment}
\includegraphics[width=\textwidth]{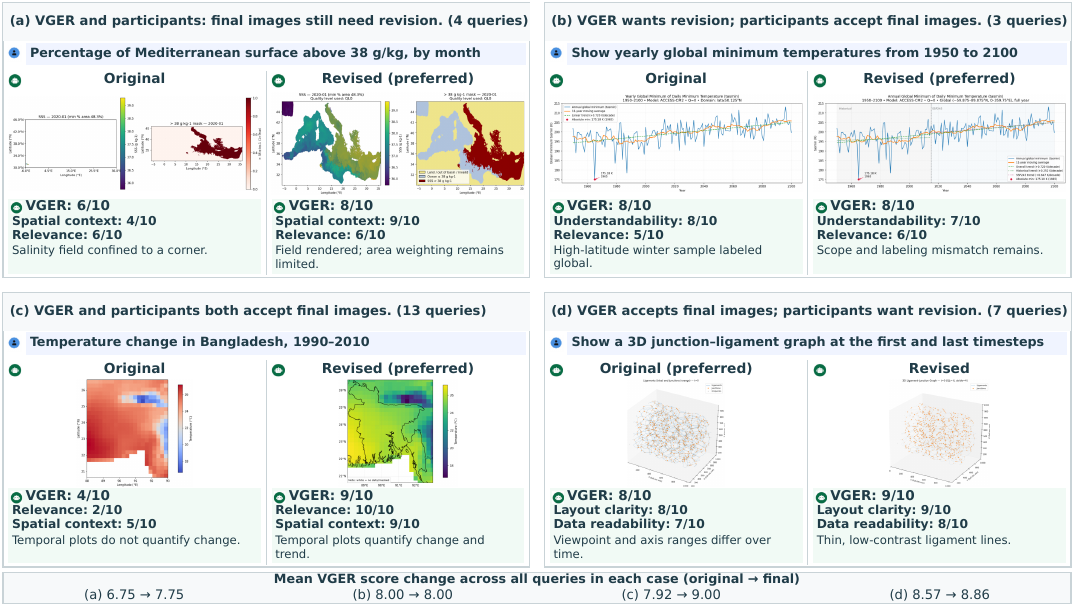}
\end{table*}

\vspace{-2mm}
\section{Discussion}
\label{sec:discussion}

\subsection{Lessons Learned}
\label{sec:lessons}

\textbf{Generalizability.} NLtoInsight demonstrates how dataset context and empirical cost profiles can guide automated exploration of large scale datasets across scientific domains. Metadata and domain documents supply context to specialized agents without loading the full dataset into the LLM. This context also lets the system flag variables that are unavailable or analyses that are impossible before committing to a large execution. The components for query interpretation, resource planning, and visual expression do not depend on a particular dataset. Although we evaluated four datasets in IDX format, they could be extended to HDF5, NetCDF, or Zarr through appropriate access tools, code handbooks, and benchmarks; efficient reduction strategies would require suitable deterministic algorithms tailored to the data format.

\textbf{Affordable Overviews.} Our Multi-agent orchestration showed that with seperate task distribution among multiple specialized agents can deliver useful insights about data to the users. Our design aligns with Shneiderman's visual information-seeking mantra: ``overview first, zoom and filter, then details on demand''~\cite{shneiderman2003eyes}. Insights that reveal directions of change, spatial/temporal patterns, ranking, and extrema from large datasets were valid more often than numerical values and ranges (Fig.~\ref{fig:insight-preservation}b); thus, showing previews involving such categories helps scientists decide what to examine further. Such previews need explicit descriptions of what the reductions may obscure, and planning should choose the reduction strategy according to the insight the query requires. Local features could instead be examined by cropping the domain, and integration with ParaView or the OpenVisus viewer could connect these overviews to detailed analysis.

\textbf{Human Intervention.} Participants valued the transparency of showing the generated code, explanations, and every revised visualization in one interface, yet rated control lowest (3.4/5). They wanted more intervention, particularly in the last, visual-revision stage of the automation. In the VGER evaluation, participants preferred revised images more often than original images. The interface displays both the original and revised visualizations, giving users access to earlier versions when a revision proves less effective. VGER judged the images for seven queries acceptable, while participants said they needed further revision. Further study is needed to calibrate automated revision criteria against human judgments.

\vspace{-3mm}
\subsection{Limitations and Future Work}
\label{sec:future}
Despite NLtoInsight's meticulous design for large-scale data exploration tasks, it has several limitations that present avenues for future work. The analytical and grounding errors from NLtoInsight could be further reduced by domain-specific checks of analytical tasks before final insight delivery.
Improvements could be made to our Vision-Guided
Evaluation Rubric to enhance the evaluation and validity of the final result. 
Empirical profiling costs during the pre-processing stage could be reduced through adaptive profiling. Future work should examine how efficiently LLM latency can be incorporated into time estimation. Future systems could enable scientists to interact with specific agents or steps in the pipeline. Our agents could also support more interactive visualizations, such as animations and richer scientific visualization techniques like isosurfaces and volume rendering, while remaining within the same resource constraints.

\bibliographystyle{IEEEtran}
\let\OLDthebibliography\thebibliography
\renewcommand\thebibliography[1]{%
  \OLDthebibliography{#1}%
  \setlength{\parskip}{0pt}%
  \setlength{\itemsep}{0pt plus 0.3pt}%
}
\vspace{-3mm}
\bibliography{TVCG/contents/references}

\vfill

\end{document}